\documentclass[aps,pra,reprint,superscriptaddress,floatfix]{revtex4-2}

\usepackage{amsmath}
\usepackage{amssymb}
\usepackage{graphicx}
\usepackage{color}
\usepackage{appendix}

\usepackage[bookmarksopen=true]{hyperref}
\usepackage[capitalise]{cleveref}
\hypersetup{
	colorlinks=true,
	linkcolor=blue,
	anchorcolor=blue,
	citecolor=blue}
\begin{document}
    \title{Quantum Reinforcement Learning for Time-Efficient Critical Metrology}

\author{Rong-Hang Chen}
\affiliation{School of Physics and Astronomy, Beijing Normal University, and Key Laboratory of Multiscale Spin Physics (Beijing Normal University), Ministry of Education, Beijing 100875, China}

\author{Guo-Hao Yang}
\email[Electronic mail: ]{ygh623671581@gmail.com}
\affiliation{Department of Electrical Engineering, The University of Texas at San Antonio, San Antonio, Texas 78249, USA}

\date{\today}

\begin{abstract}
Quantum criticality enhances the sensitivity of quantum probes to physical parameters. However, the closing excitation gap slows down adiabatic probe preparation. We use quantum reinforcement learning (QRL) to directly prepare near-critical ground states of the quantum Rabi model as probes for local estimation of the dimensionless coupling $g$ and the atomic transition frequency $\omega_0$. The learned hardware-compatible gate sequences prepare the probes with high fidelity. For equal preparation times, QRL yields substantially higher preparation fidelity than local adiabatic evolution. At the same preparation fidelity, its time-normalized quantum Fisher information (QFI) is approximately five to six orders of magnitude higher for both estimation tasks. These advantages are observed in ideal simulations and persist when QRL is trained and evaluated using a calibration-derived noise model. The QRL therefore retains the enhanced near-critical sensitivity while increasing the information obtained within a fixed sensing time.
\end{abstract}

\maketitle

\section{Introduction}

Quantum metrology exploits the parameter dependence of quantum states to estimate physical quantities such as fields, frequencies, and coupling strengths. The quantum Fisher information (QFI) sets the ultimate bound on local parameter-estimation precision~\cite{Braunstein1994PRL,Giovannetti2006PRL,Giovannetti2011NatPhoton,Toth2014JPhysA}. Quantum squeezing, entanglement, and other nonclassical resources can improve measurement sensitivity beyond classical strategies~\cite{Giovannetti2004Science,Caves1981PRD,Wineland1992PRA,Ma2011PhysRep,Pezze2018RMP,Degen2017RMP}. Such improvements do not always require entangled probes~\cite{Braun2018RMP}. Quantum criticality offers another resource for enhanced sensitivity. Near a continuous quantum phase transition, the ground state responds strongly to small parameter changes. Its QFI can therefore increase~\cite{Zanardi2006PRE,Zanardi2007PRL,Zanardi2008PRA,Invernizzi2008PRA}. This property has motivated critical quantum metrology in spin, collective, bosonic, and light-matter systems~\cite{Frerot2018PRL,Liu2021npjQI,Chu2021PRL,Ying2022Entropy,Hotter2025PRL}. However, the advantage gained from this equilibrium sensitivity also depends on the time required to prepare the probe~\cite{Rams2018PRX}.

The quantum Rabi model (QRM) provides a finite-component system in which the balance between critical sensitivity and preparation time can be studied. It describes a two-level system coupled to a bosonic mode and undergoes a normal-to-superradiant quantum phase transition in the limit of a large atomic-to-bosonic frequency ratio~\cite{Ashhab2013PRA,Hwang2015PRL,Puebla2017PRL,Cai2021NatCommun}. Its low-energy excitation spectrum exhibits critical behavior~\cite{Hwang2015PRL}. The QRM has been considered for both ground-state metrology~\cite{Garbe2020PRL} and critical quantum sensing based on dynamics~\cite{Chu2021PRL,Chen2026PRA}. We use ground states of the QRM for local estimation of the dimensionless coupling $g$ and atomic transition frequency $\omega_0$. The two tasks are defined by different parameter variations, with the remaining physical parameters held fixed in each case. In both cases, the ground-state QFI increases near the critical point. We evaluate this sensitivity together with the time required to prepare the probes.

A central challenge considered here is the preparation of near-critical probes. As the low-energy gap closes, adiabatic evolution must become slower to suppress nonadiabatic excitations~\cite{Polkovnikov2005PRB,Dziarmaga2010AdvPhys,Zurek2005PRL,Rossini2021PhysRep,Garbe2020PRL}. A longer preparation time reduces the number of independent measurements that can be performed. We therefore distinguish intrinsic QFI from time-normalized QFI. The latter is the QFI divided by the time required for preparation, measurement, and readout. It characterizes the information rate when the preparation cost is included. In the QRM, local adiabatic schedules reduce the preparation time compared with uniform sweeps but do not remove critical slowing down~\cite{Garbe2020PRL}. Our aim is to reduce this cost while preserving the enhanced near-critical sensitivity.

Several quantum-control methods have been developed to reduce the time required for adiabatic state preparation. Local adiabatic schedules adjust the sweep rate according to the instantaneous energy spectrum~\cite{Roland2002PRA}. Adiabatic quantum computation provides a broader setting for ground-state preparation~\cite{Albash2018RMP}. Shortcuts to adiabaticity can suppress nonadiabatic excitations by introducing additional controls~\cite{GueryOdelin2019RMP}. Examples include transitionless and counterdiabatic driving~\cite{Berry2009JPhysA,delCampo2012PRL,Sels2017PNAS,Lin2026PRR} and dressed-state protocols~\cite{Baksic2016PRL}. For harmonic modes, inverse engineering can shorten state preparation~\cite{Chen2010PRL}. Rapid squeezing provides another route to preparing sensitive bosonic probes~\cite{Gietka2022PRA}. However, the duration and control requirements of these protocols must also be taken into account~\cite{Campbell2017PRL,Deffner2017JPhysA}. Quantum optimal control searches for high-fidelity state preparation and unitary transformations~\cite{Palao2002PRL,Khaneja2005JMR,Werschnik2007JPhysB}, including short protocols near the quantum speed limit~\cite{Brif2010NJP,Caneva2009PRL}. Reduced-basis control methods can optimize many-body dynamics~\cite{Doria2011PRL,Caneva2011PRA}. Variational and gate-based methods provide alternatives on programmable hardware~\cite{McClean2016NJP,Wecker2015PRA}. Depending on the method, implementation may require auxiliary Hamiltonian terms or compilation of continuous controls. Some methods also require a separate optimization for each target state. 

Reinforcement learning has been used for quantum control~\cite{Bukov2018PRX,Niu2019NPJQI,Khalid2023PRR}, quantum feedback~\cite{Fosel2018PRX,Reuer2023NatCommun,Sivak2022PRX}, and state preparation and transfer~\cite{Porotti2019CommunPhys,He2021EPJQT,Zhang2019npjQI,Porotti2022Quantum,Yu2026PRR}. Related applications include spin squeezing~\cite{Chen2019PRA}, matter-wave sensing~\cite{Chih2021PRR,Chih2024PRR}, thermometry~\cite{Tan2024PRA}, and critical metrology~\cite{Xu2025QRL}. Reinforcement learning can also optimize quantum-sensor dynamics~\cite{Schuff2020NJP,Xiao2022npjQI} and control policies across parameter ranges~\cite{Xu2019npjQI,Belliardo2024Quantum}.Here we employ quantum reinforcement learning (QRL) to identify short circuits for preparing a family of near-critical probes using hardware-compatible single-qubit and entangling gates constrained by the device connectivity. We train separate policies for the $g$ and $\omega_0$ target families. Within each family, the target index conditions the gate selection for the probe states used in local parameter estimation. We optimize compact gate sequences in both ideal and calibration-derived noisy simulators. This approach avoids slow adiabatic initialization and improves the finite-time information rate while preserving near-critical sensitivity.

The remainder of this paper is organized as follows. Sec.~\ref{sec_model} introduces the QRM and the metrological framework for estimating $g$ and $\omega_0$. Sec.~\ref{sec_qrl} presents the target-conditioned QRL protocol for preparing near-critical probes. Sec.~\ref{sec_adiabatic} describes the local adiabatic benchmark. Sec.~\ref{sec_results} reports the preparation fidelity and time-normalized QFI in ideal simulations and simulations using a calibration-derived noise model. Sec.~\ref{sec_conclusion} summarizes the main conclusions.

\section{Model}
\label{sec_model}

We consider the QRM as the physical sensing model. Its ground states provide the target quantum probes in the numerical simulations. The Hamiltonian reads~\cite{Braak2011PRL,FornDiaz2019RMP,Pedernales2015SciRep,Lv2018PRX,Braumuller2017NatCommun,Zhao2025PRL,Hwang2018PRA,Felicetti2020PRL}
\begin{align}
	H = \omega a^{\dagger} a + \frac{\omega_0}{2}\sigma_z - \lambda (a + a^{\dagger})\sigma_x .
\end{align}
Here $\omega$ is the bosonic mode frequency (also denoted by $\omega_c$ as the reference frequency unit in the numerical plots) and $\omega_0$ is the transition frequency of the two-level atom. The atom-field coupling strength is $\lambda$. The operators $a^{\dagger}$ and $a$ are the creation and annihilation operators of the bosonic mode. The Pauli operators of the atom are $\sigma_i$, where $i=x,y,z$. We define the dimensionless coupling as $g = 2\lambda/\sqrt{\omega \omega_0}$ and the frequency ratio as $\eta = \omega_0/\omega$. A finite-component quantum phase transition occurs in the limit $\eta\to\infty$, with the normal phase ending at $g_c=1$. We focus on working points near the critical point in the normal phase. In the numerical comparisons, $g_0$ denotes the working point.

For local estimation of $\chi\in\{g,\omega_0\}$, the probe is the parameter-dependent ground state of the QRM
\begin{align}
    H(\chi)\left|\psi_{0}(\chi)\right\rangle = E_{0}(\chi)\left|\psi_{0}(\chi)\right\rangle .
\end{align}
Here $E_0(\chi)$ denotes the ground-state energy and $e_G=E_0/\omega_0$ is the normalized energy. We evaluate local sensitivity from small parameter changes around a chosen reference value $\chi_0$ (with the corresponding dimensionless coupling $g_0$). Our analysis concerns local parameter estimation rather than estimation over an unrestricted parameter range.
To estimate $g$, we fix $\omega$ and $\omega_0$ and vary the physical coupling according to $\lambda(g)=g\sqrt{\omega\omega_{0}}/2$. The Hamiltonian is
\begin{align}
    H_g(g) = \omega a^{\dagger} a + \frac{\omega_0}{2}\sigma_z - \frac{g}{2}\sqrt{\omega\omega_{0}} (a + a^{\dagger})\sigma_x.
\end{align}
The parameter dependence therefore enters through the interaction term.
To estimate the atomic transition frequency $\omega_0$, we instead keep $\lambda$ and $\omega$ fixed. The Hamiltonian is
\begin{align}
    H_{\omega_0}(\omega_0) = \omega a^{\dagger} a + \frac{\omega_0}{2}\sigma_z - \lambda (a + a^{\dagger})\sigma_x.
\end{align}
In this case, $g(\omega_0)= 2 \lambda / \sqrt{\omega \omega_0}$ and $\partial g /\partial \omega_0 = -g/(2\omega_0)$.

The QFI quantifies the local parameter sensitivity of the ground-state probes. For a locally unbiased estimator obtained from $M$ independent measurements, the estimation variance obeys the Cram\'er-Rao bound
\begin{align}
    \operatorname{Var}({\chi}) \geq \frac{1}{M F_{C}^{(\chi)}} \geq \frac{1}{M F_{Q}^{(\chi)}},
\end{align}
where $F_C^{(\chi)}$ and $F_Q^{(\chi)}$ are the classical Fisher information and QFI~\cite{Braunstein1994PRL,Liu2020JPhysA}. For the pure probe $\left|\psi_0(\chi)\right\rangle$, the QFI is~\cite{Liu2020JPhysA}
\begin{align}
    F_{Q}^{(\chi)} =  4 \left[\left\langle \partial_{\chi}\psi_{0} \middle|\partial_{\chi}\psi_{0} \right\rangle -\left|\left\langle\psi_{0}\middle|\partial_{\chi}\psi_{0}\right\rangle\right|^{2} \right].
\end{align}
The overlap between neighboring ground states provides an alternative expression for the QFI~\cite{Gu2010IJMPB,You2007PRE}. For nearby parameter values, we define
\begin{align}
    f_{\chi} = \left|\left\langle\psi_{0}(\chi)\middle|\psi_{0}(\chi+\delta\chi)\right\rangle\right|.
\end{align}
We denote the same overlap by $f_{\chi}$ when specifying the estimated parameter. Its small-increment limit gives
\begin{align}
    F_{Q}^{(\chi)} = 8\lim_{\delta\chi\rightarrow 0} \frac{1-f_{\chi}}{\delta\chi^{2}} .
\end{align}

To obtain the leading critical behavior, we use the low-energy normal-phase description in the limit of a large frequency ratio.

The critical part of the normal-phase ground state is a single-mode squeezed state~\cite{Garbe2020PRL}
\begin{align}
    |\psi_{\text{np}}(g) \rangle = S\left[\xi(g)\right]|0\rangle\otimes|\downarrow\rangle,
\end{align}
where $S(\xi) = \exp\{ (\xi/2)(a^{\dagger})^2- (\xi^*/2)a^2\}$ and $\xi(g) = - \log(1-g^2)/4$. Here $|0\rangle$ is the bosonic vacuum and $|\downarrow\rangle$ is the lower atomic state. Near the critical point, the squeezing parameter becomes increasingly sensitive to small parameter changes. Its contribution gives the leading QFI~\cite{Pinel2013PRA}
\begin{align}
    F_{Q}^{(\chi)} \simeq 2\left(\frac{\partial \xi}{\partial \chi} \right)^2.
\end{align}
For $g$, we have $\partial \xi/\partial g = g/[2(1-g^2)]$, which gives
\begin{align}
    F_{Q}^{(g)} \simeq \frac{g^2}{2(1-g^2)^2} \simeq \frac{1}{8(1-g)^2}.
\end{align}
Similarly, for $\omega_0$ estimation with $\lambda$ and $\omega$ held fixed, the chain rule gives
\begin{align}
    \frac{\partial \xi}{\partial \omega_0} = \frac{\partial \xi}{\partial g}\frac{\partial g}{\partial \omega_0} = -\frac{g^2}{4\omega_0(1-g^2)}.
\end{align}
The resulting QFI is
\begin{align}
    F_{Q}^{(\omega_0)}\simeq\frac{g^{4}}{8\omega_0^{2}\left(1-g^{2}\right)^{2}}\simeq\frac{1}{32\omega_0^{2}\left(1-g\right)^{2}}.
\end{align}
Both ground-state QFIs exhibit the scaling $\left(1-g\right)^{-2}$ to leading order in the large-frequency-ratio limit. This enhanced intrinsic sensitivity is a property of the QRM ground states and is independent of the preparation method. In our numerical simulations, however, the target ground states are obtained directly from the truncated QRM Hamiltonian rather than from this effective description.

We estimate the effective QFI of a probe prepared by QRL or local adiabatic evolution as~\cite{Xu2025QRL}
\begin{align}
F_{Q,\mathrm{prep}}^{(\chi)}
\simeq 8\mathcal{F}^{(\chi)}\frac{1-f_\chi}{(\delta\chi)^2},
\end{align}
where $\mathcal{F}^{(\chi)}=\langle\psi_0(\chi)|\rho_{\mathrm{prep}}^{(\chi)}|\psi_0(\chi)\rangle$ is its preparation fidelity. Here $\rho_{\mathrm{prep}}^{(\chi)}$ denotes the prepared state.
As $g$ approaches $g_c$, the low-energy gap closes and the adiabatic probe preparation time $t_p$ increases. For a total sensing time $T$, the number of independent measurements is $M={T}/{(t_{p}+\tau_{m})}$. Here $\tau_m$ is the measurement and readout time. A longer preparation time reduces the number of possible measurements. We account for this cost through the time-normalized QFI
\begin{align}
    \bar{F}_{Q}^{(\chi)} = \frac{F_{Q,\mathrm{prep}}^{(\chi)}}{t_{p}+\tau_{m}}. \label{eq:tnqfi}
\end{align}
This quantity describes the information gained per unit time, taking preparation, measurement, and readout into account. When the preparation time is much longer than the measurement and readout time, it reduces to
\begin{align}
    \bar{F}_{Q}^{(\chi)}\simeq\frac{F_{Q,\mathrm{prep}}^{(\chi)}}{t_{p}}. \label{eq:tnqfi_approx}
\end{align}
The comparisons below use Eq.~\eqref{eq:tnqfi_approx} to evaluate the preparation-limited information rate, omitting the measurement and readout overhead $\tau_m$.
We therefore compare QRL and local adiabatic preparation through both preparation fidelity and time-normalized QFI.

\section{Quantum reinforcement learning probes}
\label{sec_qrl}

\begin{figure}[!t]
  \centering
  \includegraphics[width=8.5 cm]{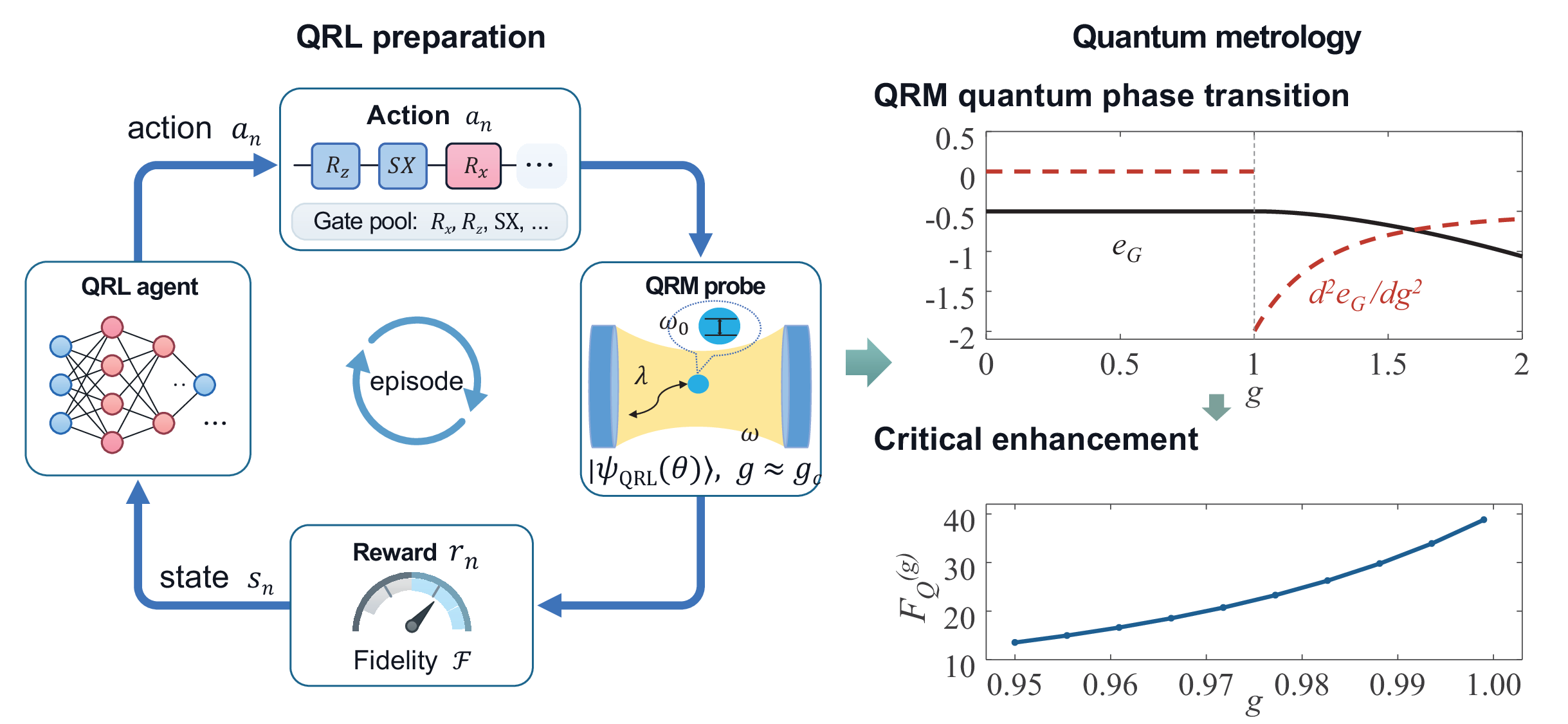}
  \caption{Schematic of quantum reinforcement learning for criticality-based quantum metrology. The left panel illustrates the QRL protocol for preparing near-critical quantum probes of the QRM. The agent selects quantum gates and updates its policy using rewards based on the target-state fidelity. The elementary gates shown in the schematic illustrate the implementation of logical rotations. The upper plot on the right shows the ground-state energy $e_G$ and its second derivative with respect to $g$, illustrating the quantum phase transition at $g_c=1$ in the large frequency ratio limit. The lower plot illustrates the increase in the ground-state QFI $F_Q^{(g)}$ as the coupling approaches the critical point. The parameters are $\omega=\omega_c=2\pi\times 200\,\mathrm{Hz}$ and $\eta=50$. The bosonic Fock space is truncated to $N_b=128$ levels and encoded together with the two-level atom in an eight-qubit register.}
  \label{fig1}
\end{figure}

The proposed scheme is illustrated in Fig.~\ref{fig1}. A target-conditioned QRL agent learns quantum gate sequences for preparing QRM ground states near the critical point. At each step, the agent selects an action from the allowed gate set, and the resulting change in fidelity with respect to the target ground state determines the reward. Over repeated episodes, the agent learns short gate sequences that prepare high-fidelity probes for local estimation of $g$ and $\omega_0$. Near the critical point, the enhanced ground-state QFI provides increased parameter sensitivity, while the short preparation time improves the time-normalized QFI.

Our protocol separates offline circuit optimization from the online sensing stage. During offline optimization, the target-conditioned QRL agent interacts with an ideal or noise-calibrated classical simulator. It searches for compact gate sequences that prepare each reference probe at a known parameter value $\chi_j$, with corresponding working point $g_0$ and target index $j$. The final accepted gate sequence is then compiled and executed to initialize the near-critical probe during online sensing. The prepared probe is then used for local estimation of $\chi$. Circuit optimization is performed at the known reference value $\chi_j$ before sensing begins. Thus, probe initialization avoids critical slowing down without requiring knowledge of the fluctuation $\delta\chi$ or online quantum state tomography.

For each parameter scan $\chi\in\{g,\omega_0\}$, we use $k=10$ normalized QRM ground states as targets, denoted by $\mathcal{T}_{\chi}=\{\lvert\psi^{(\chi)}_j\rangle\}_{j=1}^{k}$. Here $\lvert\psi_j^{(\chi)}\rangle=\lvert\psi_0(\chi_j)\rangle$, and $\chi_j$ is the known reference value for target $j$. To represent the QRM on a quantum register, we truncate the bosonic Fock space to the lowest $N_b=128$ levels while retaining both atomic states, encoding the resulting $2N_b=256$-dimensional Hilbert space into $n=8$ qubits (seven for the bosonic mode and one for the two-level atom). The encoded initial state is $\rho_0=\lvert0\rangle\!\langle0\rvert^{\otimes n}$.
At fixed target $j$, trajectory $i$ has a budget of $D=32$ proposed gates. The state evolution over the proposal horizon is
\begin{align}
    \rho_{i,t+1}&=\mathcal{M}_{i,t}(\rho_{i,t}),\\
    \rho_{i,D}&=\mathcal{M}_{i,D-1}\circ\cdots\circ
    \mathcal{M}_{i,0}(\rho_0),
    \label{eq:qrl_channel_sequence}
\end{align}
where $\rho_{i,0}=\rho_0$, and the effective map $\mathcal{M}_{i,t}$ equals the action channel $\mathcal{E}_{a_{i,t}}$ when the proposal is accepted and the identity channel when it is rejected. Here $\mathcal{E}_{a_{i,t}}$ is a unitary channel in the ideal state-vector simulation and a calibrated noisy channel in the density-matrix simulation.
For target $j$, the gate-resolved preparation fidelity of trajectory $i$ is
\begin{align}
    \mathcal{F}_{j,i,t} = \mathcal{F}_j(\rho_{i,t})=\langle\psi^{(\chi)}_j\rvert\rho_{i,t}
    \lvert\psi^{(\chi)}_j\rangle.
    \label{eq:qrl_fidelity}
\end{align}
For each target family and simulation setting, we perform three independent training runs with different random seeds. Within each run, the same conditional policy is used for all ten target indices.

In the classical offline simulator, the quantum state $\rho_{i,t}$ undergoes Markovian dynamics. The agent receives only a compressed observation. The learning task is therefore formulated as a partially observable Markov decision process (POMDP) to guide circuit discovery. The policy input is
\begin{align}
o_{i,t}=\bigl[\mathbf{p}_{i,t},e_t(t),e_j(j),\mathcal{F}_{j,i,t}\bigr]\in\mathbb{R}^{9},
    \label{eq:qrl_observation}
\end{align}
where $\mathbf{p}_{i,t} = (\langle \hat n\rangle_{i,t}, \langle x\rangle_{i,t}, \langle p\rangle_{i,t}, \langle x^2\rangle_{i,t})$ is a four-component feature vector evaluated on the state $\rho_{i,t}$, with the bosonic number operator $\hat n = a^\dagger a$ and canonical quadratures $x = (a + a^\dagger)/\sqrt{2}$ and $p = i(a^\dagger - a)/\sqrt{2}$. Here $e_t(t)$ and $e_j(j)$ are two-component sinusoidal embeddings of the gate step and target index, respectively. Neither the full state vector nor the density matrix is supplied to the policy.

We distinguish the physical estimation parameter $\chi$, the gate-control angles $(\theta,\phi,\lambda_U)$, and the trainable policy-network parameters $\boldsymbol{w}$. All QFI derivatives are taken with respect to $\chi$, while policy optimization acts on $\boldsymbol{w}$. In particular, the dimensionless angle $\lambda_U$ is distinct from the atom-field coupling strength $\lambda$. The policy network is a shared multilayer perceptron with two hidden layers of width $512$. The network has four output branches. They produce two gate-type logits, eight single-qubit-selection logits, fourteen directed CNOT-pair logits, and three Gaussian means for the raw $U_3$ parameters. A global trainable three-component log-standard-deviation vector determines the continuous-action variances. The target index is represented by the sinusoidal encoding above. 
At each step, the policy first selects the logical gate type $m_{i,t}\in\{U_3,\mathrm{CNOT}\}$. A single-qubit action specifies $q_{i,t}\in\{0,\ldots,7\}$ and the three continuous angles in 
\begin{align}
U_3(\theta,\phi,\lambda_U)=
\begin{pmatrix}
\cos(\theta/2) & -e^{i\lambda_U}\sin(\theta/2)\\
e^{i\phi}\sin(\theta/2) & e^{i(\phi+\lambda_U)}\cos(\theta/2)
\end{pmatrix}.
\label{eq:qrl_u3}
\end{align}

The gate type, single-qubit index, and directed CNOT pair are sampled from categorical distributions. For a $U_3$ action, the raw parameters $\mathbf{z}$ are sampled from a diagonal Gaussian distribution. With $u_\ell=\operatorname{sigmoid}(z_\ell)$, the gate-control angles are 
\begin{align}
\theta&=\arccos(1-2u_0),\\
\phi&=2\pi u_1,\qquad \lambda_U=2\pi u_2.
\end{align}
Thus $\theta\in[0,\pi]$ and $\phi,\lambda_U\in[0,2\pi]$. The policy log probability includes the corresponding log-Jacobian correction. During deterministic evaluation, the trained policy is used for offline circuit synthesis within the same simulator-assisted filtering loop. Discrete actions are selected by argmax, and the Gaussian mean is transformed into gate angles. Only proposals that pass the monotonic fidelity filter are retained for the compiled sensing circuit.

A CNOT action selects a directed control--target pair on the calibrated linear chain of physical qubits $0$--$7$. Each of the seven undirected edges supports both directions, giving fourteen CNOT actions. The $U_3$ and CNOT gates thus form a hardware-compatible logical action set. In the noisy simulator, they are compiled into the calibrated native-gate operations.

During offline training and circuit synthesis, we use a monotonic fidelity filter to guide policy exploration. For a proposed action $a_{i,t}$, let $\tilde{\rho}_{i,t+1}=\mathcal{E}_{a_{i,t}}(\rho_{i,t})$ denote the candidate state and $\Delta \mathcal{F}_{j,i,t}=\mathcal{F}_j(\tilde{\rho}_{i,t+1})-\mathcal{F}_j(\rho_{i,t})$ the resulting fidelity change. A proposed gate is accepted if $\Delta \mathcal{F}_{j,i,t}>0$ in the ideal simulator or $\Delta \mathcal{F}_{j,i,t}\geq0$ in the noisy simulator; otherwise, the proposal is rejected. The state transition and step reward are given by
\begin{equation}
(\rho_{i,t+1},r_{i,t})=
\begin{cases}
(\tilde{\rho}_{i,t+1},\Delta \mathcal{F}_{j,i,t}), & \text{if accepted},\\
(\rho_{i,t},r_{\mathrm{rej}}), & \text{if rejected},
\end{cases}
\label{eq:qrl_reward}
\end{equation}
with a rejection penalty $r_{\mathrm{rej}}=-0.01$. A rejected proposal leaves the quantum state unchanged but still counts toward the episode limit $D$. Thus, $D$ limits the total number of gate proposals during offline search rather than the depth of the final circuit. Both the fidelity feature $\mathcal{F}_{j,i,t}$ and the monotonic filtering rule are used only in the classical simulation environment to prune suboptimal gates during circuit discovery. For actual metrological deployment, rejected proposals are discarded and only the sequence of accepted gates is compiled and executed on the quantum register. The physical probe preparation time $t_p$ is therefore determined only by the hardware durations of the compiled accepted gates.

We train the policy using a single-update policy-gradient variant of group relative policy optimization (GRPO)~\cite{Shao2024DeepSeekMath,Schulman2017PPO}. At each policy iteration, we sample one target state $j\in\{1,\dots,k\}$ and roll out a group of $G=4$ trajectories $\{\tau_i\}_{i=1}^{G}$ conditioned on that same target. Grouping trajectories by target allows returns to share a target-specific baseline. It also avoids mixing targets with different initial fidelities or preparation difficulties. Instead of training a separate critic network, we evaluate the cumulative episode return of each trajectory over the $D$ proposal steps,
\begin{equation}
\begin{aligned}
R_i &= \sum_{t=0}^{D-1} r_{i,t}\\
    &= \mathcal{F}_j(\rho_{i,D})-\mathcal{F}_j(\rho_0)
       +N_i^{\mathrm{rej}}r_{\mathrm{rej}},
\end{aligned}
\label{eq:qrl_return}
\end{equation}
where $N_i^{\mathrm{rej}}$ is the number of rejected proposals. By Eq.~\eqref{eq:qrl_reward}, the return equals the net fidelity gain minus the accumulated rejection penalties. For a fixed final fidelity and number of rejections, it is independent of the specific step indices at which those rejections occur. We normalize the trajectory returns within the group to obtain the group-relative advantage,
\begin{align}
\widehat A_i &= \frac{R_i-\mu_R}{\sigma_R+\epsilon_A},
&\mu_R &= \frac{1}{G}\sum_{i=1}^{G}R_i,
\label{eq:qrl_advantage}
\end{align}
where $\sigma_R$ is the group standard deviation of $\{R_i\}_{i=1}^{G}$ and $\epsilon_A=10^{-8}$. Following GRPO~\cite{Shao2024DeepSeekMath}, the trajectory-level advantage $\widehat A_i$ is assigned to every decision step $t$ of trajectory $i$.
Trajectories are collected with the current policy. The sampled actions, observations, and group-relative advantages remain fixed during the next optimization step. The policy parameters are updated by maximizing the group-relative policy-gradient surrogate
\begin{align}
\mathcal{J}_{\mathrm{PG}}(\boldsymbol{w})
={}&\frac{1}{GD}\sum_{i=1}^{G}\sum_{t=0}^{D-1}
\widehat A_i\log\pi_{\boldsymbol{w}}(a_{i,t}\mid o_{i,t}).
\label{eq:qrl_grpo_objective}
\end{align}
Because training begins from a randomly initialized policy rather than a pretrained reference model, no reference-policy KL penalty is imposed.

The training parameters are summarized in Table~\ref{tab:qrl_implementation}. The ideal and noisy runs use the same network architecture and training hyperparameters. Each training iteration performs one full-batch Adam update using the newly collected group of trajectories.

\begin{table}[t]
\caption{
Training hyperparameters used in the ideal and noisy simulations.
}
\label{tab:qrl_implementation}
\small
\begin{ruledtabular}
\begin{tabular}{lc}
Setting & Value\\
\hline
Training iterations per run & $2{,}000$\\
Independent random seeds & $3$\\
Targets per family & $10$\\
Maximum gate proposals & $32$\\
GRPO group size $G$ (per target) & $4$\\
Optimizer & Adam\\
Learning rate & $10^{-4}$\\
Adam $(\beta_1,\beta_2)$ & $(0.9,0.999)$\\
Adam numerical epsilon & $10^{-8}$\\
Adam weight decay & $0$\\
Advantage epsilon $\epsilon_A$ & $10^{-8}$\\
Rejection reward & $-0.01$\\
Evaluation interval & $10$ iterations\\
Optimizer updates per iteration & $1$ full batch\\
\end{tabular}
\end{ruledtabular}
\end{table}

The ideal simulator evolves pure state vectors. The noisy simulations use a PyTorch density-matrix simulator based on an IBM Boston calibration snapshot. 
Thermal-relaxation channels constructed from the calibrated $T_1$ and $T_2$ times and gate-dependent depolarizing channels are applied to the eight-qubit subgraph. Logical $U_3$ operations are compiled into an $R_Z$--$SX$--$R_Z$--$SX$--$R_Z$ sequence, and a logical CNOT is implemented as $H_t$--$CZ_{c,t}$--$H_t$ on an allowed coupling edge. Our benchmark concerns probe preparation rather than subsequent projective measurements. We therefore calculate the preparation fidelity directly from the density matrix without sampling measurement outcomes. The calibrated noise model includes gate-dependent depolarizing channels and $T_1/T_2$ thermal relaxation. Readout assignment errors affect the subsequent classical measurement stage and are excluded from the state-preparation benchmark. The calibration parameters and the construction of the native-gate noise channels are described in Appendix~\ref{app:implementation-noise}.

\section{Adiabatic protocol}
\label{sec_adiabatic}


We adopt local adiabatic evolution as the reference protocol for state preparation. The adiabatic error depends on the excitation gap and the rate at which the control parameter is varied~\cite{Jansen2007JMP,Lidar2009JMP}. The sweep starts at $g=0$, where the ground state is the product of the bosonic vacuum and the lower atomic state. The coupling is increased within the normal phase until it reaches the target working point
\begin{align}
    g_{\mathrm f} = 1 - \delta, \qquad 0 < \delta \ll 1,
\end{align}
where $\delta$ is the distance from the critical point. In the infinite-frequency-ratio limit, the normal-phase ground state has the squeezed-vacuum form discussed in Sec.~\ref{sec_model}. Its low-energy excitation gap is~\cite{Garbe2020PRL,Hwang2015PRL}
\begin{align}
    \epsilon(g)=\omega \sqrt{1-g^2}.
\end{align}
The excitation gap vanishes as $g\to 1^{-}$. As a result, adiabatic state preparation requires an increasingly long time. We therefore stop the sweep at a near-critical point $g_{\mathrm f}<1$.

The preparation time can be reduced by optimizing the adiabatic schedule~\cite{Rezakhani2009PRL}. A local adiabatic sweep proceeds faster when the excitation gap is large and slows down near the critical point. This choice suppresses excitations in the small-gap region without slowing the entire evolution. In the low-energy description, the coupling sweep mainly connects the ground state to the second excited state of the same parity. To leading order in adiabatic perturbation theory, the excitation probability is estimated as
\begin{align}
    P_{\mathrm{ex}}(g) \simeq \frac{\dot{g}^{2}g^2}{32\omega^{2}(1-g^2)^3}. \label{Pex}
\end{align}
To keep this excitation probability small throughout the sweep, we choose
\begin{align}
    \frac{dg}{dt}= \gamma\omega(1-g^2)^{3/2} ,
\end{align}
where $0 < \gamma \ll 1$ is the adiabaticity parameter. Substitution into Eq.~(\ref{Pex}) gives
\begin{align}
    P_{\mathrm{ex}}(g)\simeq \frac{\gamma^2g^2}{32} \leq \frac{\gamma^2}{32}.
\end{align}
This estimate describes the local nonadiabatic excitation probability and is not a general bound on the final excitation probability. Within this approximation, decreasing $\gamma$ reduces nonadiabatic excitations at the cost of a longer sweep. Integrating the schedule gives~\cite{Garbe2020PRL}
\begin{align}
    t(g)= \int_{0}^{g} \frac{d g'}{\gamma\omega(1-g'^2)^{3/2}} = \frac{g}
{\gamma\omega\sqrt{1-g^2}}.
\end{align}
Inverting this relation gives the time-dependent coupling
\begin{align}
    g(t) = \frac{\gamma\omega t}{\sqrt{1+(\gamma\omega t)^2}}.
\end{align}
The time needed to reach $g_{\mathrm f}$ is
\begin{align}
    T_{\mathrm{ad}} = \frac{g_{\mathrm f}}
{\gamma\omega \sqrt{1-g_{\mathrm f}^{2}}}.
\end{align}
With $g_{\mathrm f}=1-\delta$, this becomes
\begin{align}
    T_{\mathrm{ad}} = \frac{1-\delta}{\gamma\omega \sqrt{2\delta-\delta^2}}
\simeq \frac{1} {\gamma\omega \sqrt{2\delta}}.
\end{align}

At fixed $\gamma$, the local adiabatic preparation time scales as $T_{\mathrm{ad}}=O(\delta^{-1/2})$. The near-critical region dominates the preparation time because the sweep rate decreases as the energy gap closes. A constant-speed linear sweep with the same order of final nonadiabatic error instead requires $T_{\mathrm{lin}}=O(\delta^{-3/2})$. The optimized schedule therefore reduces the preparation time but does not eliminate critical slowing down. Rate optimization also reduces excitations in more general nonlinear sweeps through a quantum critical point~\cite{Barankov2008PRL}. The time $T_{\mathrm{ad}}$ sets the adiabatic preparation cost used in the time-normalized QFI comparison below. We compare this benchmark with the duration of the learned gate sequences, both at equal preparation time and at matched preparation fidelity.

\section{Numerical results}
\label{sec_results}

For each of the two families of ten target states and each simulation setting, we train three independent target-conditioned policies with different random seeds.
This gives twelve runs in total. Each run uses $2{,}000$ policy iterations, at most $32$ gate proposals per trajectory, and a GRPO group size of $G=4$ trajectories per sampled target. During training, we evaluate the current policy deterministically on all ten target indices every ten policy iterations. For each target, we also retain the gate sequence with the highest fidelity found during training. 

\begin{figure}[!t]
  \centering
  \includegraphics[
    width=\columnwidth
  ]{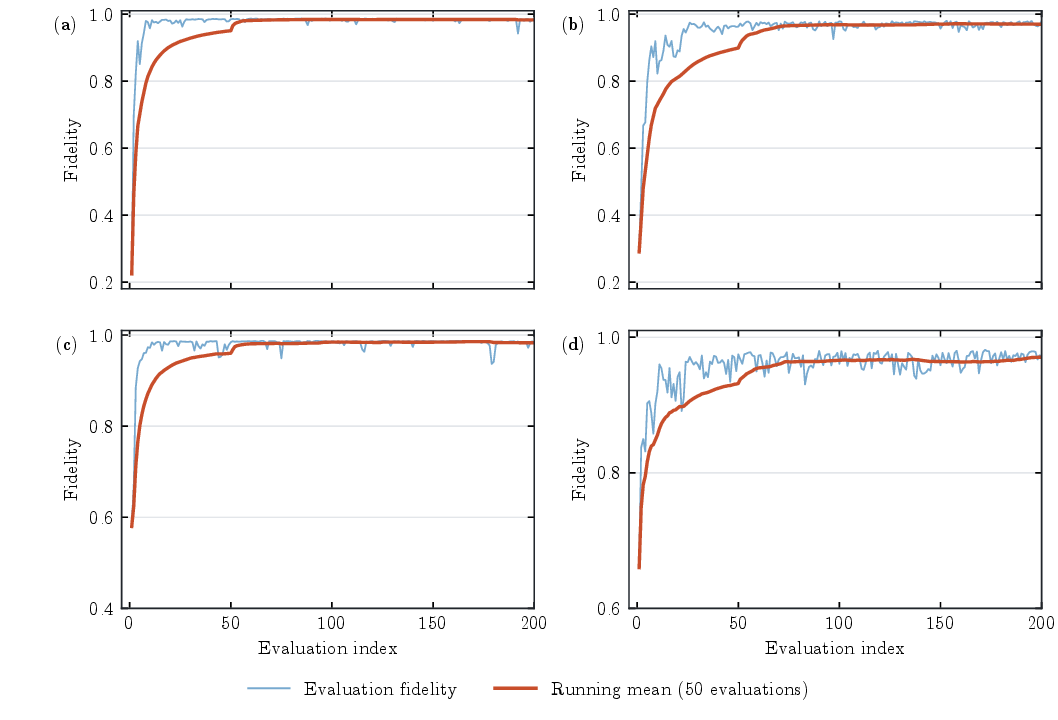}
  \caption{
    Mean fidelity of the ten target-conditioned evaluations during training.
    Evaluations are performed every ten policy iterations:
    (a) $g$ scan under ideal simulation,
    (b) $g$ scan under calibration-derived noise,
    (c) $\omega_0$ scan under ideal simulation, and
    (d) $\omega_0$ scan under calibration-derived noise.
    The thin curves show the instantaneous evaluation means, while the thick
    curves show the running means over 50 evaluations.
    Ideal training rapidly reaches the high-fidelity regime, whereas noisy
    training converges more gradually and exhibits larger fluctuations.
  }
  \label{fig:training-curves}
\end{figure}

The training dynamics in Fig.~\ref{fig:training-curves} show an initial rapid increase in fidelity followed by a slower improvement. In the ideal simulations, the mean evaluation fidelity exceeds $0.9$ within the first few evaluation intervals and quickly converges to a high-fidelity plateau. The noisy density-matrix simulations show a similar trend but converge more slowly and less smoothly. Each accepted action is evaluated after native-gate compilation and propagation through noisy channels. The policy is trained and evaluated directly in the calibration-derived noisy environment, allowing noise-aware optimization throughout training. Because of these late-stage fluctuations, Fig.~\ref{fig:training-curves} tracks the instantaneous evaluation fidelity during training, whereas the metrological comparisons below use the highest-fidelity gate sequences retained from each run.

\begin{figure}[t]
    \centering
    \includegraphics[width=\columnwidth]
    {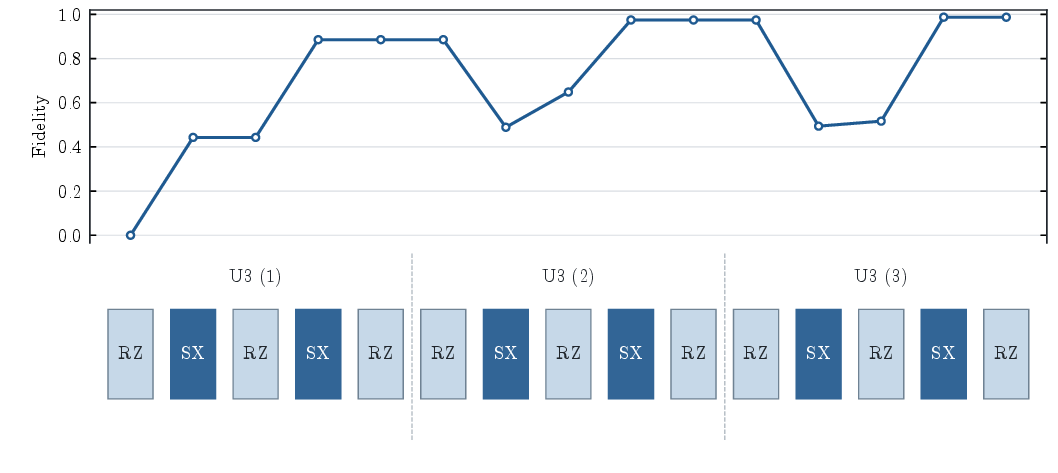}
    \caption{
    Example of a learned gate sequence for the $\omega_0$-estimation family under calibration-derived noise. The example uses seed 1 and the lowest coupling target ($j=1$, corresponding to $g_0=0.95$). The lower panels show the native-gate expansion of three successive logical $U_3$ rotations. The upper panel reports the cumulative target-state fidelity after each native gate across the three compiled blocks.
    The native-gate convention and noise parameters are given in Appendix~\ref{app:implementation-noise}.
    }
    \label{fig:noisy-gate-sequence-omega}
\end{figure}

Across the target families, the selected high-fidelity sequences mainly contain single-qubit $U_{3}$ rotations. CNOT operations are available throughout training but occur only rarely. Typically, the first few accepted rotations yield the largest fidelity gains, while later gates further improve the overlap with the target state. Three factors contribute to this behavior. First, under the single-step monotonic fidelity filter ($\Delta \mathcal{F}_{j,i,t} > 0$ or $\Delta \mathcal{F}_{j,i,t} \ge 0$), every accepted gate must produce an immediate non-negative gain in target-state fidelity. Starting from $|0\rangle^{\otimes 8}$, an isolated CNOT gate either acts trivially on unexcited control qubits or temporarily reduces the overlap with the target ground state unless paired with later single-qubit rotations. Consequently, step-by-step greedy acceptance prunes unpaired entangling proposals before multi-step entangling blocks can form. Second, the low-excitation manifold carries most of the probability weight in the truncated basis. Early single-qubit rotations can therefore align the primary basis components and capture much of the target-state overlap along dominant quadratures. Third, in the noisy environment, avoiding compiled entangling gates reduces circuit duration and the associated depolarizing and relaxation errors. An example of a learned gate sequence is shown in Fig.~\ref{fig:noisy-gate-sequence-omega} for the $\omega_0$-estimation family at the lowest coupling target ($j=1$, corresponding to $g_0 = 0.95$). Three logical $U_3$ rotations act successively on physical qubits $q_0$, $q_2$, and $q_3$, with each rotation compiled into a native $R_Z$--$SX$--$R_Z$--$SX$--$R_Z$ sequence. After propagation through the associated noisy native-gate channels, the cumulative preparation fidelity reaches approximately $0.885$, $0.974$, and $0.986$ after the three successive blocks. This demonstrates that the agent can synthesize compact, high-fidelity circuits for near-critical target states.

\begin{figure}[htb]
  \centering
  \includegraphics[width=8.5 cm]{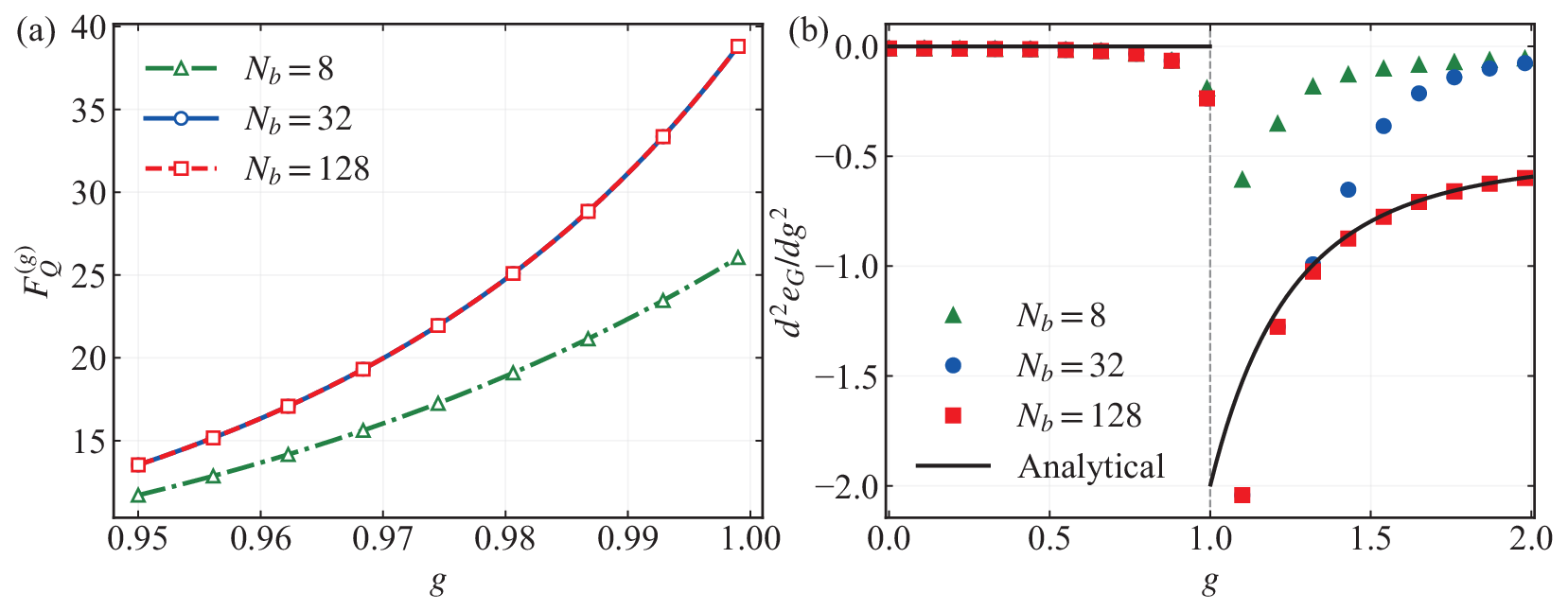}
  \caption{Convergence with increasing bosonic truncation dimension $N_b$. (a) Ground-state QFI $F_Q^{(g)}$. (b) Second derivative $d^2e_G/dg^2$ of the normalized ground-state energy. The black solid curve denotes the analytical result. All other parameters follow Fig.~\ref{fig1}.}
  \label{fig4}
\end{figure}

Figure~\ref{fig4} shows the dependence of the ground-state QFI $F_Q^{(g)}$ and the energy derivative $d^2e_G/dg^2$ on the bosonic truncation dimension $N_b$. The numerical results approach convergence as $N_b$ increases. We use $N_b=128$ in the subsequent simulations.

\begin{figure}[!htbp]
  \centering
  \includegraphics[width=8.5 cm]{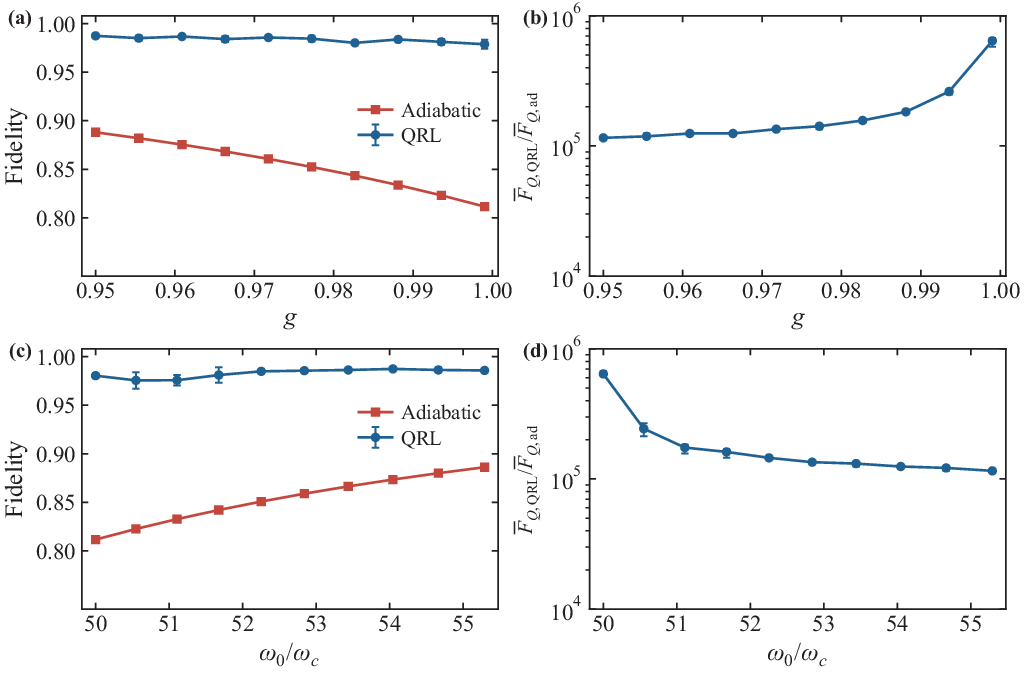}
  \caption{Comparison of QRL and local adiabatic preparation for critical quantum metrology without noise. (a,c) Preparation fidelity at equal preparation time for estimating (a) the dimensionless coupling $g$ and (c) the atomic transition frequency $\omega_0$. Blue circles and red squares denote QRL and local adiabatic preparation, respectively. (b,d) Corresponding ratios of time-normalized QFI at matched preparation fidelity. The horizontal axes show $g$ in (a,b) and $\omega_0/\omega_c$ in (c,d). Other fixed parameters are the same as in Fig.~\ref{fig1}.}
  \label{fig:qrl_adiabatic_ideal}
\end{figure}

We compare the learned gate sequences with local adiabatic evolution using the preparation fidelity at equal preparation time and the time-normalized QFI at matched preparation fidelity. The latter is evaluated using Eq.~\eqref{eq:tnqfi_approx}, with the respective preparation times of the two methods.
Figure~\ref{fig:qrl_adiabatic_ideal}(a),(c) shows that the QRL probes retain high fidelity across both parameter scans, while local adiabatic evolution gives lower fidelity at the same preparation time. As the critical point is approached, the adiabatic fidelity decreases in the $g$ scan. In the $\omega_0$ scan, the adiabatic fidelity increases with $\omega_0/\omega_c$ over the plotted range because increasing $\omega_0$ at fixed $\lambda$ and $\omega$ reduces $g=2\lambda/\sqrt{\omega\omega_0}$, moving the system away from criticality and widening the excitation gap.
At the same preparation fidelity, the ratio of time-normalized QFI between QRL and local adiabatic preparation is on the order of $10^5$ to $10^6$. This represents an improvement of approximately five to six orders of magnitude in the time-normalized QFI. Both tasks show the same order of improvement in the information rate.

\begin{figure}[!htbp]
  \centering
  \includegraphics[width=8.5 cm]{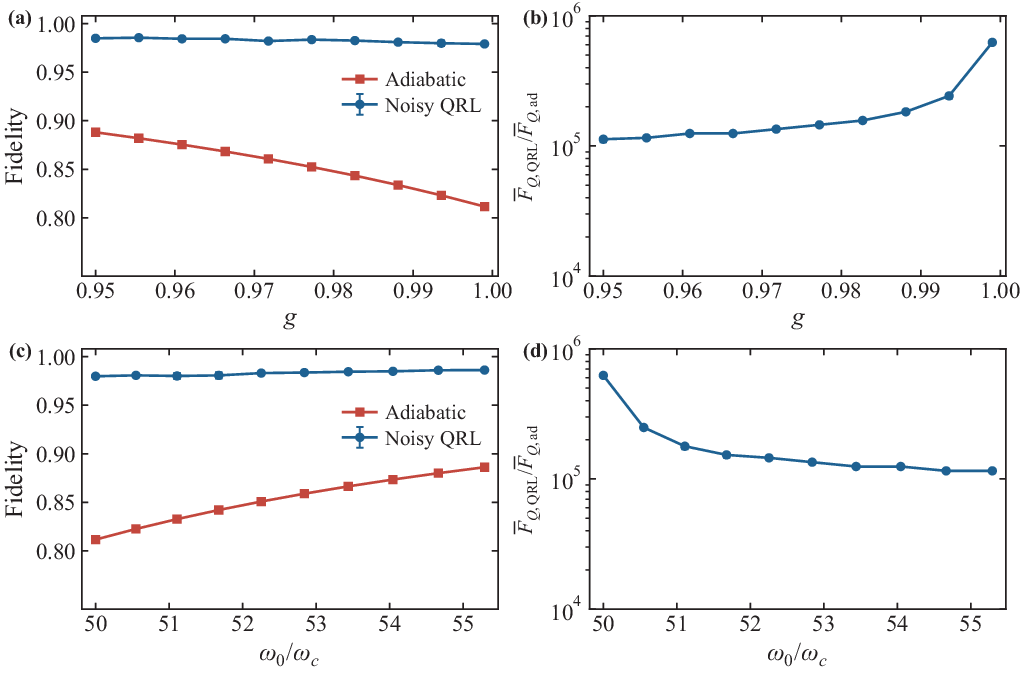}
  \caption{Comparison of QRL and local adiabatic preparation for critical quantum metrology with calibration-derived noise. The QRL protocol is trained and evaluated using the noise model. (a,c) Preparation fidelity at equal preparation time for estimating (a) $g$ and (c) $\omega_0$. Blue circles and red squares denote QRL and local adiabatic preparation, respectively. (b,d) Corresponding ratios of time-normalized QFI at matched preparation fidelity. The horizontal axes show $g$ in (a,b) and $\omega_0/\omega_c$ in (c,d). Other fixed parameters are the same as in Fig.~\ref{fig1}.}
  \label{fig:qrl_adiabatic_noisy}
\end{figure}
Figure~\ref{fig:qrl_adiabatic_noisy} presents the comparison using the calibration-derived noise model for QRL optimization and evaluation. QRL retains high fidelity for both estimation tasks. For equal preparation times, its fidelity is again substantially higher than that of local adiabatic preparation. At the same preparation fidelity, the ratio of time-normalized QFI remains on the order of $10^5$ to $10^6$, confirming that the five-to-six-orders-of-magnitude advantage persists under noise-aware optimization.
Together, the two comparisons distinguish the intrinsic critical sensitivity from the cost of probe preparation. QRL does not alter the closing of the energy gap or the intrinsic critical scaling of the QFI in the QRM. It reaches the target states through short hardware-compatible gate sequences rather than a slow adiabatic path. The shorter preparation time is the main source of the larger finite-time information rate in both simulation settings.

\section{Conclusion}
\label{sec_conclusion}

Near-critical QRM ground states provide sensitive probes for estimating both the dimensionless coupling $g$ and the atomic transition frequency $\omega_0$. Local adiabatic preparation becomes increasingly slow as the excitation gap closes. Preparation time must therefore be taken into account when evaluating the information obtained within a finite sensing time.
The target-conditioned QRL protocol prepares these probes directly through short hardware-compatible gate sequences. For equal preparation times, the learned sequences achieve substantially higher fidelity than local adiabatic evolution. At the same preparation fidelity, they give approximately five to six orders of magnitude larger time-normalized QFI for both estimation tasks. This advantage appears in ideal simulations and persists when QRL is optimized and evaluated with the calibration-derived noise model.
The QRL preserves useful near-critical sensitivity while greatly reducing probe preparation time. This allows the enhanced equilibrium sensitivity to yield a larger finite-time information rate.

\section{Acknowledgements}
This work was supported by the Quantum Science and Technology National Science and Technology Major Project (2023ZD0300200), the National Natural Science Foundation of
China under Grant No.~62461160263, and the Guangdong Provincial Quantum Science Strategic Initiative under Grant No.~GDZX2505004.

\bibliography{QRL}
\appendix

\section{Calibration parameters and noise implementation}
\label{app:implementation-noise}

\subsection{Calibration snapshot and active subgraph}

The noise model uses the IBM Boston calibration snapshot dated
14 May 2026 at 11:45:04 UTC. These parameters refer to a particular
calibration snapshot and should not be treated as time-independent hardware
constants. All random seeds use the same calibration parameters,
network architecture, optimizer settings, and connectivity.

Only physical qubits $0$--$7$ are used. Their native
CZ connectivity forms the linear chain
\begin{equation}
0\!-\!1\!-\!2\!-\!3\!-\!4\!-\!5\!-\!6\!-\!7.
\end{equation}
Each undirected edge supplies two directed CNOT actions,
yielding fourteen control--target choices.

The per-qubit parameters are listed in
Table~\ref{tab:qubit_calibration}. The calibration lists the
same depolarizing probability for ID, RX, SX, and X on
each active qubit. The corresponding single-qubit gate duration
is $32\,\mathrm{ns}$. Virtual $R_Z$ operations have zero duration
and zero listed depolarizing error on all eight active qubits.

\begin{table*}[t]
\caption{
Per-qubit parameters from the IBM Boston calibration snapshot.
Here $\tau_{\mathrm{1q}}$ is the single-qubit gate duration,
$p_{\mathrm{1q}}$ is the listed depolarizing probability shared
by ID, RX, SX, and X, and $e_{\mathrm{ro}}$ is the reported
readout assignment error. All error and conditional-probability
entries are percentages. The readout parameters are documented
for completeness but do not enter the directly evaluated
density-matrix fidelity.
}
\label{tab:qubit_calibration}
\small
\setlength{\tabcolsep}{5pt}
\begin{ruledtabular}
\begin{tabular}{crrrrrrrr}
Qubit
& $T_1$
& $T_2$
& $\tau_{\mathrm{1q}}$
& $p_{\mathrm{1q}}$
& $p_{R_Z}$
& $e_{\mathrm{ro}}$
& $P(0\mid1)$
& $P(1\mid0)$\\
&
$(\mu\mathrm{s})$
& $(\mu\mathrm{s})$
& $(\mathrm{ns})$
& $(\%)$
& $(\%)$
& $(\%)$
& $(\%)$
& $(\%)$\\
\hline
0 & 224.901 & 370.890 & 32 & 0.01434 & 0.00000
  & 0.19531 & 0.19531 & 0.19531\\
1 & 283.562 & 454.529 & 32 & 0.01373 & 0.00000
  & 0.43945 & 0.68359 & 0.19531\\
2 & 16.308 & 29.380 & 32 & 0.06948 & 0.00000
  & 1.68457 & 3.22266 & 0.14648\\
3 & 186.813 & 192.166 & 32 & 0.01016 & 0.00000
  & 0.29297 & 0.29297 & 0.29297\\
4 & 255.149 & 332.112 & 32 & 0.01789 & 0.00000
  & 0.68359 & 0.87891 & 0.48828\\
5 & 329.484 & 563.296 & 32 & 0.01751 & 0.00000
  & 0.58594 & 0.63477 & 0.53711\\
6 & 273.685 & 366.559 & 32 & 0.01365 & 0.00000
  & 0.46387 & 0.63477 & 0.29297\\
7 & 135.771 & 173.502 & 32 & 0.01268 & 0.00000
  & 0.51270 & 0.78125 & 0.24414\\
\end{tabular}
\end{ruledtabular}
\end{table*}

Across the eight active qubits, the mean $T_1$ and $T_2$ values
are $213.209\,\mu\mathrm{s}$ and $310.304\,\mu\mathrm{s}$,
respectively. Their ranges are $16.308$--$329.484\,\mu\mathrm{s}$
and $29.380$--$563.296\,\mu\mathrm{s}$.
The mean listed single-qubit depolarizing probability is
$0.02118\%$, with a range of $0.01016$--$0.06948\%$.
The mean readout assignment error is $0.60730\%$,
with a range of $0.19531$--$1.68457\%$.

The native two-qubit parameters are given in
Table~\ref{tab:cz_calibration}. Six CZ edges have duration
$68\,\mathrm{ns}$, whereas edge $2$--$3$ has duration
$88\,\mathrm{ns}$. The mean listed CZ depolarizing probability
is $0.40395\%$, with a range of $0.05405$--$1.48760\%$.

\begin{table}[t]
\caption{
Native CZ calibration parameters on the active eight-qubit
chain. The error column gives the listed CZ depolarizing
probability, not the error of the full compiled CNOT operation.
}
\label{tab:cz_calibration}
\small
\begin{ruledtabular}
\begin{tabular}{ccc}
CZ edge & Duration $(\mathrm{ns})$ & Error $(\%)$\\
\hline
$0$--$1$ & 68 & 0.05405\\
$1$--$2$ & 68 & 1.48760\\
$2$--$3$ & 88 & 0.82992\\
$3$--$4$ & 68 & 0.06915\\
$4$--$5$ & 68 & 0.12501\\
$5$--$6$ & 68 & 0.14123\\
$6$--$7$ & 68 & 0.12069\\
\end{tabular}
\end{ruledtabular}
\end{table}

\subsection{Native-gate sequences and noise channels}

In the noisy simulations, each logical $U_3$ gate is compiled into the native sequence
\begin{align}
\mathcal{S}_{U_3}(\theta,\phi,\lambda_U)
={}&R_Z(\phi+\pi)\,SX
\nonumber\\
&{}\times R_Z(\theta+\pi)\,SX\,R_Z(\lambda_U),
\label{eq:implemented_u3_sequence}
\end{align}
where the Euler-angle parameterization and native-gate decomposition follow the standard $U$-gate convention in Qiskit. A logical CNOT gate on an allowed coupling edge is compiled as
\begin{align}
\operatorname{CNOT}_{c\rightarrow t}
&=H_t\,CZ_{c,t}\,H_t,\\
H&=R_Z(\pi/2)\,SX\,R_Z(\pi/2).
\end{align}
The calibration provides errors for native $CZ$ gates rather than compiled CNOT gates. The noisy CNOT channel therefore includes two noisy Hadamard decompositions on the target qubit and one noisy $CZ$ gate. Each operation includes depolarizing errors and thermal relaxation. Consequently, the overall error of a compiled CNOT gate exceeds the standalone $CZ$ depolarizing probability listed in Table~\ref{tab:cz_calibration}.

Through the $U_3$ and CNOT decompositions above, circuit execution on the active subgraph relies exclusively on native $SX$, virtual $R_Z$, and $CZ$ operations. Virtual $R_Z$ gates are implemented with zero duration and no gate error in the noise model. For each $SX$ gate, we construct a thermal-relaxation channel using the qubit's calibrated $T_1$ and $T_2$ times over the $32\,\mathrm{ns}$ gate duration. All active qubits satisfy the physical constraint $T_2 \le 2T_1$. For each $CZ$ gate, thermal relaxation acts on both control and target qubits according to their respective coherence times and the edge-specific gate duration. In both cases, the corresponding single-qubit or two-qubit depolarizing channel is applied immediately after the thermal-relaxation channel.

Finally, Table~\ref{tab:qubit_calibration} lists the asymmetric readout assignment probabilities $P(0|1)$ and $P(1|0)$ for completeness. As discussed in Sec.~\ref{sec_qrl}, they do not enter the density-matrix state-preparation fidelities.

\end{document}